\documentclass[%
 reprint,
 amsmath,amssymb,
aps,
pra,superscriptaddress]{revtex4-2}

\usepackage{graphicx}
\usepackage{dcolumn}
\usepackage{bm}
\usepackage{braket}
\usepackage{comment}
\usepackage{enumerate}%
\usepackage[utf8]{inputenc}
\usepackage[T1]{fontenc}
\usepackage{hyperref}

\begin{document}
\preprint{APS/123-QED}

\title{Postprocessing of Trojan-Horse Back-Reflections in High-Dimensional Time-Bin Quantum Key Distribution}
\newcommand{\FraunhoferAffil}{Fraunhofer Institute for Applied Optics and Precision Engineering, Albert-Einstein-Strasse 7, 07745 Jena, Germany}

\author{Beatriz Lopes da Costa}
\email{m.beatriz.costa@tecnico.ulisboa.pt}
\affiliation{\FraunhoferAffil}
\affiliation{Instituto Superior Técnico, Universidade de Lisboa}
\affiliation{Physics of Information and Quantum Technologies Group, Centro de Física e Engenharia de Materiais Avançados (CeFEMA)}\affiliation{PQI — Portuguese Quantum Institute}

\author{Carlos Andres Melo Luna}%
\affiliation{\FraunhoferAffil}

\author{Karin Burger}%
\affiliation{\FraunhoferAffil}

\author{Fabian Steinlechner}
\affiliation{\FraunhoferAffil}
\affiliation{%
Friedrich Schiller University Jena, Abbe Center of Photonics, Albert-Einstein-Strasse 7, 07745 Jena, Germany}%

\author{Christopher Spiess}%
\email{christopher.spiess@iof.fraunhofer.de}
\affiliation{\FraunhoferAffil}

\date{\today}

\begin{abstract}
High-dimensional quantum states are a promising resource for quantum key distribution (QKD), offering increased secure key rates and reliable low error rates in telecom networks when encoding in the temporal degree-of-freedom. While the practical security of two-dimensional systems against an idealized eavesdropper has been extensively studied, the practical implementation issues in high-dimensional systems are far less explored. Here, we experimentally explore postprocessing strategies available to an eavesdropper to maximize the extraction of secure bits from the back-reflected light in a Trojan-horse attack on parts of a QKD system employing four-dimensional time-bin states. We find that the amount of information the eavesdropper recovers depends on the relation between the time it takes the probe light to reach the reflection point after exiting the intensity modulator and the temporal bin width. Furthermore, we find that systems employing four-dimensional time-bin states consistently leak less information to this attack than systems employing two-dimensional states. We propose countermeasures to mitigate Trojan-horse attacks in time-bin setups. Our results provide insights into Trojan-horse vulnerabilities in high-dimensional time-bin QKD implementations and highlight the importance of system-specific practical security analyses.
\end{abstract}


\maketitle


\section{Introduction}
Quantum key distribution (QKD) enables the establishment of shared secret keys between distant parties by leveraging fundamental principles of quantum mechanics \cite{BB84}. Security proofs for QKD demonstrate that such keys can be generated with information-theoretic security under well-defined assumptions about the devices used \cite{PhysRevLett.85.441,MayersProof}. However, in practical implementations, device characteristics can deviate from these models and open side-channels that allow an eavesdropper to gain additional information about the key \cite{RevModPhys.74.145,Lo2014}.

\par
Eve can extract information through Trojan-horse attacks by injecting bright light into the quantum channel \cite{Vakhitov01112001} and taking advantage of unwanted reflections within the QKD transceiver. Such reflections can happen at any interface between optical media with different refractive indices. If the probe light passes through any state-preparation or measurement device, the back-reflected signal can carry information about the shared secret key back to Eve. These attacks have already been experimentally demonstrated against commercial QKD systems \cite{Sajeed.2017,Jain.2014}. 
\begin{figure}[ht]
\includegraphics[width=\linewidth]{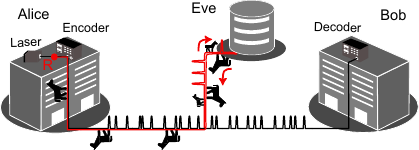}
\caption{\label{fig:schematic_tha}Illustrative schematics of a Trojan-horse attack on a QKD setup.}
\end{figure}
\par
Therefore, it is crucial for a QKD setup to guarantee its security against known Trojan-horse attacks, or devise suitable countermeasures \cite{PhysRevA.109.042608}. Practical security bounds have already been proposed \cite{Lucamarini.2015,PhysRevA.97.042335,Navarrete.2022}, where properties of optical devices are used to bound the information leaked to Eve and thereby ensure security. However, they rely on model assumptions that may not hold in practice, and should be complemented with experimental validation. In \cite{Sushchev2024}, bounds were introduced using fewer assumptions for polarization and phase-encoding but not for time-bin encoding.
\begin{figure*}[ht]
\includegraphics[width=\linewidth]{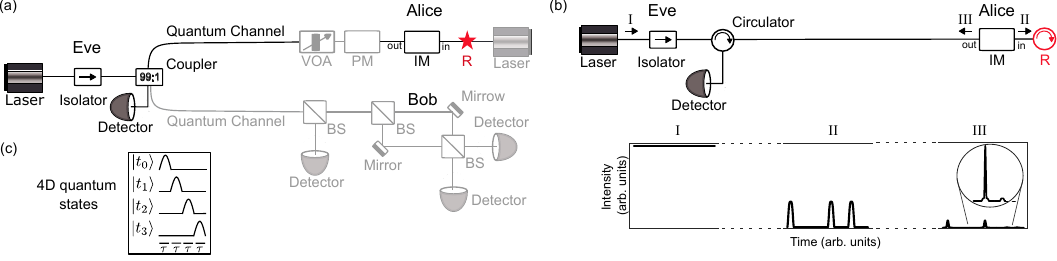}
\caption{\label{fig:detailedsetup} (a) Trojan-horse attack on a QKD setup implementing a four-dimensional three-state one-decoy time-bin BB84 protocol. In most implementations reported to date, Alice uses an Intensity Modulator (IM) based on a Mach-Zehnder Interferometer and a Phase Modulator (PM) to respectively control the time of arrival and relative phase of weak coherent pulses. A Variable Optical Attenuator (VOA) reduces the intensity to the single-photon level. Bob measures incoming pulses in the $\mathcal{Z}$ basis with $50\%$ probability, using a Beam Splitter (BS) for passive basis choice and a single-photon detector to record the time of arrival. Measurements on the $\mathcal{X}$ basis are performed using a Mach-Zehnder interferometer with a path delay equal to one time-bin duration. Eve carries out the attack by injecting continuous-wave light into Alice's setup via a laser and a 99:1 optical coupler and detecting the back-reflected light. She targets reflections arising from interfaces after the light has been modulated, i.e. between Alice’s laser source and the IM, leading to information leakage on the time-bin degree of freedom. (b) Experimental setup. Bob's setup is omitted. Alice's PM and VOA are also excluded for simplicity. A circulator replaces both the 99:1 coupler and the reflection point. Eve sends continuous light (I) into the IM, which modulates it. The light exits through the IM's input port (II), reflects at point R, and returns (III), carrying information shaped by the distance between the IM and R. (c) Four-dimensional quantum states $\ket{t_n}$, ($n = 0, 1, 2, 3$), each in its respective temporal mode that covers a bin width of $\tau$.}
\end{figure*}
\par
Yet, time-bin states are widely employed in QKD networks due to their robustness in optical fiber transmission and for supporting high-rate communication  \cite{InterEuropenQuantumNetwork,Bacco2019,PRXQuantum.3.010332,TimeBinQKDOptica}. Moreover, their high-dimensional implementation has recently gained considerable interest \cite{Islam2017,Vagniluca2020}, as it offers increased secure key rates while being more tolerant to errors \cite{Sheridan2010}. Given the widespread use of time-bin encoding, it is crucial to understand the practical implications of Trojan-horse attacks on QKD systems employing time-bin states of different dimensions.
\par
To bridge this gap, we explore a postprocessing strategy for an eavesdropper performing the Trojan-horse attack with classical intensity-resolving detectors. The attack aims at critical modules of prepare-and-measure time-bin encoded QKD systems with the goal to assess the vulnerability. We model the attack through numerical simulations and design a prediction algorithm that exploits correlations in the back-reflected probe light signal to maximize the eavesdropper's ability to guess the qudit sequence. We experimentally demonstrate the attack and observe good agreement with the predictions of our model.
\par
The quantities reported here are those achieved by a specific, experimentally realized eavesdropper; they therefore lower-bound the information leakage of a given implementation rather than upper-bound it in the sense of a rigorous security proof. Such lower-bounds nonetheless provide practical insights and are particularly relevant for the growing effort towards evaluation and certification of QKD systems.

\section{Implementation} \label{sec:Implementation}

\subsection{Predicting the qudits} 
We quantify the information extracted by an eavesdropper targeting 2D and 4D time-bin states emitted by representative modules typically used in prepare-and-measure QKD systems \cite{Islam2017}. The eavesdropper aims to find the Z-basis quantum states that are emitted from Alice's sender unit. This is particularly attractive as those states are typically used for key extraction and hence are sent with a much higher probability than states in the X basis \cite{Islam2017,Boaron2018,Vagniluca2020}. Furthermore, the analysis tools required for an eavesdropper are much simpler, since no interferometers are required. The four-dimensional quantum states are emitted with a clock rate $f_{\text{rep}} = 1/(4\tau)$, in one out of four temporal modes $\ket{t_n}$ ($n = 0, 1, 2, 3$), each covering a bin width of $\tau$ (Fig. \ref{fig:detailedsetup}(c)). We modify a standard four-dimensional QKD system (Fig. \ref{fig:detailedsetup}(a)) and create a representative scenario to deploy our attack in a simplified experimental setup (Fig. \ref{fig:detailedsetup}(b)). 
\par
Eve shines bright continuous-wave light into Alice's setup, and analyses back-reflections arising from reflection points located between the laser and the intensity modulator (IM), which is used to prepare the temporal states. The position of the point of reflection affects the temporal characteristics of the back-reflected signal detected by Eve. Specifically, this position determines the times at which the the probe light returns to the IM for the second time, therefore dictating when the probe light is attenuated by the modulator or when it is not. Whether the probe light is attenuated at a given time determines which states in the qudit sequence are detected by the eavesdropper. In the literature, it is widely accepted that Eve's ability to acquire information is determined by the distinguishability of the states returned to her \cite{Sushchev2024}. Therefore, for time-bin encoding, experimental parameters which influence the temporal characteristics of the probe light's waveform will influence the attack's performance. To account for the influence that the reflection point's position has on the probe light's final pattern, we define the normalized round-trip time
\begin{equation}
    \nu = \frac{2L\times n}{ c \times \tau}, \label{eq:normalized_roundtrip_delay}
\end{equation}
where $L$ is the distance between the IM and the reflection point, $n$ is the refractive index of the fiber and $c$ the speed of light. This dimensionless parameter quantifies the propagation delay between the probe light's two passes through the IM in units of the bin width $\tau$. It is chosen because it abstracts the specific physical distance $L$ and pulse duration $\tau$ into a single characteristic value that governs the probe light's final waveform. Consequently, any combination of $L$ and $\tau$ yielding the same $\nu$ produces identical back-reflected signals detected by Eve.
\par
Eve can potentially retrieve three distinct classes of back-reflections, categorized by the interaction between the probe light and the IM:
\begin{enumerate}
    \item probe light that arrives at the IM outside its transmission window on both passes, and is therefore attenuated by the IM's full extinction twice
    \item probe light that arrives at the IM inside its transmission window on only one pass, and is therefore attenuated by the IM's full extinction once.
    \item probe light that arrives at the IM inside its transmission window on both passes, and is therefore never attenuated by the IM's full extinction.
\end{enumerate}
These classes correspond to increasing levels of average optical power back-reflected to Eve. The temporal profile of these back-reflections is a function of the normalized round-trip time $\nu$, the state dimensionality, and the key values encoded during the probe's transit. Eve's ability to correctly determine the transmitted quantum state depends on which back-reflection classes her equipment can resolve. For example, if the signal-to-noise ratio is insufficient to distinguish type 3 back-reflections from the background, then her attack yields zero information.
\par
For a probe light injected with a fixed power, the total system attenuation determines the class of back-reflections Eve is able to detect. We identify two detection regimes, one where Eve is only able to detect type $3$ back-reflections, and a second one where type $2$ also become discernible. Within a given detection regime, decreasing the total system attenuation will increase the amplitude of the back-reflected probe light signal, but it will only lead to more information about the qudit sequence if a new type of back-reflection becomes detectable by Eve.  While this binary division into two regimes is strictly valid for integer and half-integer values of $\nu$, intermediate values may give rise to more complex leakage behavior (see Appendix~\ref{appendix:attenuation_backreflections}).
\par
The discussion so far concerns the signal classes which exist in the back-reflected light. Whether Eve can exploit these depends also on the processing of the signal. Specifically, a key parameter of this processing is the detection threshold, defined as the minimum number of standard deviations of the oscilloscope's noise floor above which a signal must reach for Eve to consider it detectable. While the SNR is fundamentally determined by the system attenuation and detection equipment noise, the detection threshold is a tunable parameter which allows Eve to control the trade-off between the amount of qudits she will attempt to predict and the error rate. Lowering the threshold increases the fraction of qudits Eve attempts to predict, at the cost of the reliability of those predictions. Conversely, a higher threshold minimizes error rates but results in Eve making a prediction over a smaller amount of qudits. To further reduce the error rates, signals analyzed with a low threshold were smoothed with a Savitzky–Golay filter \cite{SavitzkyGolayFilter}, reducing high-frequency noise while preserving the temporal position and shape of the pulse peaks. 
\par
To retrieve the transmitted key from the final probe light signal, Eve requires a processing algorithm, which maps optical patterns to values in Alice's raw transmitted key. We have considered two algorithms, with different levels of complexity. The first one is the single-cycle algorithm (SA), where each clock cycle is processed individually and mapped to a given qudit sent by Alice. The second one consists in a more advanced correlation-assisted algorithm (CA), which analyses correlations between several measured clock cycles in the final probe signal in order to guess a given transmitted state, therefore increasing Eve's success probability. For more details on both algorithms, please refer to Appendix~\ref{apendix:prediction_algorithm}. 
\par
To analyze the performance of both prediction algorithms under different experimental conditions, we introduce the prediction ratio
\begin{equation}
    \text{PR(\%)} = \frac{\text{Number of qudits correctly predicted}}{\text{Number of qudits sent}}.
\end{equation}
When using the CA, we assume a conservative strategy where Eve abstains from predicting qudits when there is no full certainty over the prediction (Appendix~\ref{apendix:prediction_algorithm}), thereby maximizing the prediction accuracy at the cost of a lower-bounded prediction ratio. In this case, another relevant figure of merit is the prediction accuracy
\begin{equation}
    \text{PA(\%)} = \frac{\text{Number of qudits correctly predicted}}{\text{Number of qudits predicted}}.
\end{equation}
As shown in Sec.~\ref{seq:Experimentalresults}, the CA achieves a PA of $100$\% across all standard cases, showing only a slight reduction under extreme noise conditions. Because Eve's baseline accuracy starts at $100$\%, adopting a strategy where she randomly guesses uncertain qudits will decrease her prediction accuracy by introducing errors, even as her prediction ratio increases. Furthermore, we assume that Eve knows the optimal starting point for her attack. A detailed explanation of this assumption is provided in Appendix~\ref{appendix:optimalstartingpoint}.  
\begin{figure*}[ht]
\includegraphics[width=\linewidth]{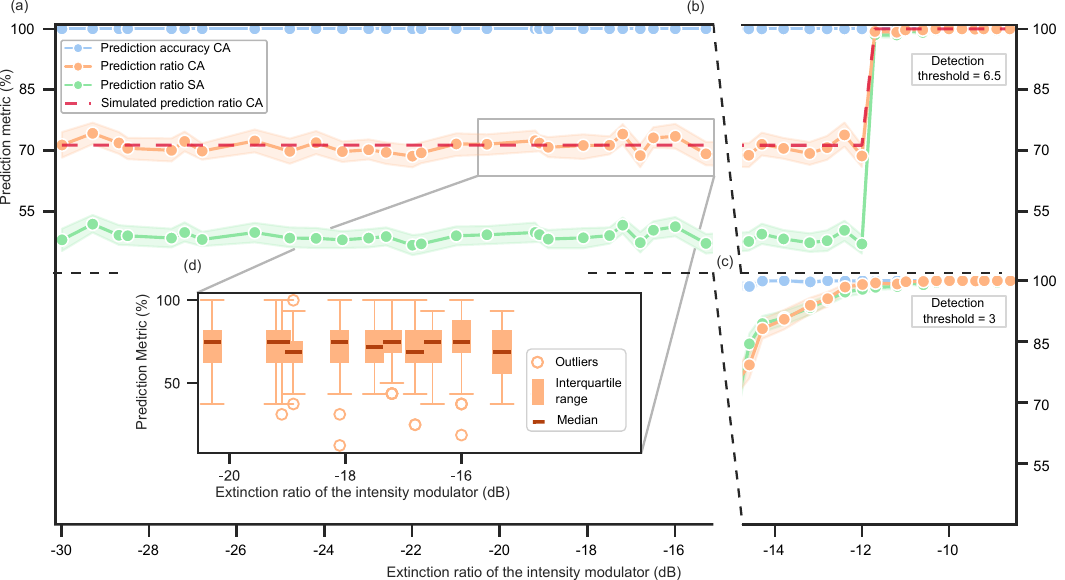}
\caption{\label{fig:Figure3} Trojan-horse attack performance metrics for the prediction of four-dimensional time-bins with a normalized round-trip time $\nu = 8.5$. The horizontal axis represents the extinction ratio (ER) of the intensity modulator in Alice's setup. In subfigures (a), (b), and (c), the points represent the mean performance metrics over $100$ different qudit sequences, each with $16$ qudits. Metrics for the performance of the correlation-assisted algorithm (CA) and the single-cycle algorithm (SA) are shown. The circles are connected by solid lines for better visibility. The shaded regions around each point represent the $95\%$ confidence interval of the mean. Subfigures (a) and (b) show the results when considering a high detection threshold (DT), corresponding to DT = 6.5, while subfigure (c) shows the results when considering a low DT of 3. Subfigure (d) is a boxplot that shows the prediction rate distribution per key by the CA. Each box represents the interquartile range, the horizontal line marks the median and the whiskers extend to cover the entire data range, excluding outliers, which are represented by hollow circles. The expected prediction ratio of the CA, obtained from simulation, is also shown with a dashed red line.}
\end{figure*}
\subsection{Experimental Setup}\label{seq:Experimentalresults}
The experimental setup, shown in Fig~\ref{fig:detailedsetup}(b), consists of a path-independent electro-optic intensity modulator with insertion loss of $3.5$\,dB and bandwidth of 10\,GHz. Eve employs a fast detector with a single-mode fiber input, a conversion gain of $19$~V/W and a bandwidth of 12\,GHz. The detector allows measuring the envelope of the received light with 8-bit vertical resolution in real time which is exploited as core feature in our processing algorithm. The full temporal envelope is constructed by a strict loss budget and 20\,mW of probe light injected by Eve through a circulator with 4-dB insertion loss (IL). In our scenario, the reflection point is imitated by a circulator that attenuates the back-reflected light by $8$\,dB. Regarding the IM, polarization paddles were placed at the input and output ports and manually adjusted to ensure an optimal polarization state. In these conditions, the IL of the modulator was measured at $3.5$~dB. Therefore, the setup provides a total base attenuation of approximately $23$\,dB.
\par
\section{Results} \label{sec:Results}
\par
\subsection{Varying Extinction Ratios}
The attack is implemented on four-dimensional qudits with a normalized round-trip time $\nu = 8.5$ and different extinction ratios (ERs) of Alice's IM. Varying the ER allowed to explore Eve's gain for different values of total system attenuation. Details on how the extinction ratio of the IM is changed are available in Appendix~\ref{apendix:IM}. For each ER, we evaluate the attack across 100 randomly generated sequences with the size of 16 qudits. In the experimental setup shown in Figure~\ref{fig:detailedsetup}(b), the light takes approximately $59.5$~ns from its first pass through the IM until its second pass. Therefore, to achieve a normalized round-trip delay of $8.5$, the time-bin width was set to $\tau = 7$~ns. 
\par
For ERs between $-30$~dB and $-14.6$~dB, Fig.~\ref{fig:Figure3}(a) shows an average prediction ratio of $70\%$ correctly predicted qudits by the CA, and $50\%$ by the SA, assuming the aforementioned conservative strategy with no random guessing. This corresponds to the case where Eve is only able to detect back-reflections which are never attenuated by the IM's extinction ratio (type 3 back-reflections). In contrast, for ERs lower than $-11.7$~dB and $-14.6$~dB, Fig.~\ref{fig:Figure3}~(b) and Fig.~\ref{fig:Figure3}~(c) respectively show that the average prediction ratio increases to $100\%$. This corresponds to the case where Eve can also detect back-reflections corresponding to probe light which was attenuated once by the IM's extinction ratio (type 2 back-reflections). In both cases, the experimentally obtained prediction ratio of the CA is in exact agreement with the behavior expected from our simulations (see Appendix \ref{apendix:accuraciessimulation}). The transition between the two cases results in a sharp rise at an ER of approximately $-12$~dB for a high detection threshold (Fig.~\ref{fig:Figure3}(b)). For a lower detection threshold (Fig.~\ref{fig:Figure3}(c)), the rise becomes smoother, reflecting the impact of noise in the algorithm's performance. 
\par
As illustrated in Fig.~\ref{fig:Figure3}(a) and (b), the CA benefits significantly from exploiting correlations in the probe signal, achieving a $20$\,\% increase in prediction ratio over the SA. Notably, the CA maintained a $100$\,\%  prediction accuracy across nearly all tested qudit sequences. The only deviations occurred at low detection thresholds (Fig.~\ref{fig:Figure3}(c)), where the average accuracy remained above $98.5$\,\%. As discussed previously, this accuracy loss happens when the algorithm attempts to identify back-reflections that are comparable in magnitude to the noise background. Specifically, for ERs slightly larger than $-14.6$, type 2 back-reflections are comparable to the background noise. 
\par
Finally, the attack's performance exhibits high variance across different $16$-qudit raw transmitted keys. As illustrated in Fig.~\ref{fig:Figure3}(d), individual qudit prediction accuracies ranges from below $25$\,\% to $100$\,\%. Nonetheless, the average over the $100$ random qudit sequences of each ER remained stable, converging to approximately $70$\,\% when only type 3 back-reflections were detectable, and reaching $100$\,\% once type 2 also became detectable. These results show that while individual finite-key sequences can leak different amounts of information, the overall security of the system is determined by the detectability of the different back-reflection classes rather than the specific key. 

\subsection{Varying the normalized round-trip time}
In this section we present our experimental study on the influence of the normalized round-trip time $\nu$ on the attack's performance. In our simplified experimental setup the reflection point was fixed, therefore we obtained different $\nu$ values by varying the bin width $\tau$. As a representative example, we implemented the attack against all integer and half-integer values of $\nu$ in the range $2$--$8$, but we emphasize that a system-specific analysis should be performed for each implementation. Furthermore, we have conducted this analysis using an ER of $25$~dB, corresponding to the case where Eve can only discern back-reflections corresponding to probe light which is never actively attenuated at the IM (type 3 back-reflections). This case was chosen because, as discussed in the previous section, it corresponds to the lowest amount of information extracted by Eve, making it the most meaningful scenario for testing the attack’s limitations. 

\begin{figure}[ht]
\includegraphics[width=\linewidth]{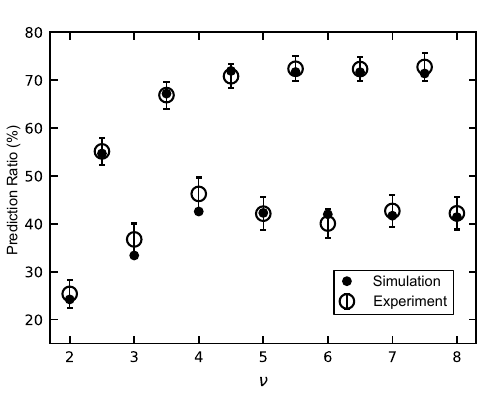}
\caption{\label{fig:Figure4} Comparison of the CA's prediction ratio between experiment (open circles) and simulation (black stars) for different values of $\nu$, with a fixed ER of $25$~dB. Experimental points represent the average percentage of correctly predicted four-dimensional time-bins across $100$ random sequences of $16$ qudits; error bars denote the $95\%$ confidence interval. Simulation points correspond to the average percentage over all possible sequences extrapolated to $L=16$ using an asymptotic model fitted to exact simulations of smaller sequences. The mean absolute deviation between experiment and simulation is $2.1\%$, corresponding to an average relative mismatch of $4.6\%$.}
\end{figure}
The results using the CA are displayed in Fig.~\ref{fig:Figure4}, where, for each $\nu$, we consider the average prediction rate over $100$ different sequences with $16$ qudits. The prediction accuracy for all $1300$ sequences was $100\,\%$. Overall, half-integer $\nu$'s consistently correspond to a higher prediction ratio for Eve, compared to integer ones. Half-integer values correspond to the case where Eve's probe light, after passing through the IM for the first time, returns to the IM a second time right at the middle of its transmission window. This systematically increases Eve's prediction ratio in comparison to the integer case, where the probe light enters the IM for the second time always at the start of a new time-bin, and therefore the patterns of back-reflections are less diverse. Additionally, we note that higher $\nu$'s tend to increase Eve's prediction ratio. For a fixed $\tau$, this corresponds to reflection points further away from the IM, while for a fixed reflection point, it corresponds to smaller bin widths. This happens because higher $\nu$'s result in higher amount of correlations in the probe signal, resulting in more information that can be predicted by the CA. 
\begin{figure*}[ht]
\includegraphics[width=\linewidth]{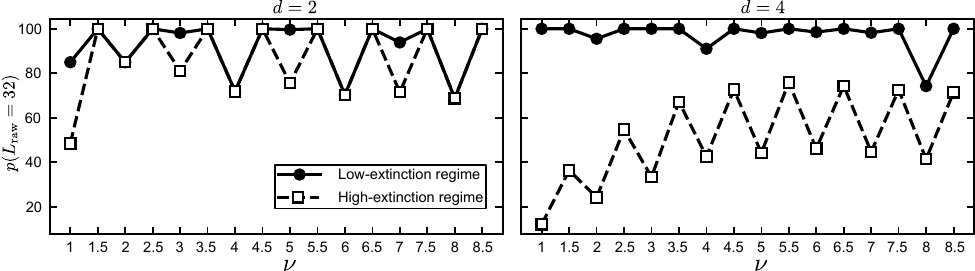}
\caption{\label{fig:Figure5} Comparison of the attack's simulated effectiveness for two time-bin dimensions: $d=2$ and $d=4$. The average percentage of correctly predicted bits in a final raw key with $32$ bits, $ p_d^{\text{bit}}(L_{\text{key}} = 32)$, is shown for different $\nu$ values. For each dimensionality, results for high-extinction and low-extinction are shown. For better visibility, the points are connected by solid lines for low-extinction and by dashed lines for high-extinction.}
\end{figure*}
\par
We also found that the experimental results agree well with the simulation, with a mean absolute deviation of $2.1\%$. These deviations arise from three main factors. First, our dataset was limited to only $100$ random keys per $\nu$ value, so outliers can strongly affect the mean. Second, as explained in Appendix~\ref{apendix:accuraciessimulation}, simulating the average prediction for all possible $16$-qudit sequences would require evaluating approximately $4.3 \times 10^9$ realizations, which is computationally demanding. To address this, we fitted simulation results for smaller sequences and extrapolated them to larger sequences, introducing small potential inaccuracies. Third, deviations can result from pulse distortions that naturally occur in experiment and overall noise not considered in the simulation.
\par
Overall, the results show that $\nu$ has a significant impact on Eve's ability to predict the qudit sequence, motivating the need for an individual analysis to each time-bin QKD setup and its corresponding set of $\nu$ values. In the next section, simulated predictions will be used to study the impact of $\nu$ on Eve's prediction ratio with dimensionality $d=2$, and compare it to the case of $d=4$.  

\subsection{Generalization to other dimensions}
In this section, we use our simulation to study how the dimensionality $d$ of the temporal states affects Eve's ability to predict the qudit sequence. To establish a comparison between results for different dimensions, we consider the length in bits of final raw key,
\begin{equation}
    L_{\text{raw}} = n_d\times \log_2(d),
\end{equation}
where $n_d$ is the number of transmitted quantum states for a given protocol's dimensionality. Let $p(L_{\text{raw}})$ denote the average fraction of bits that Eve learns from a raw key of size $L_{\text{raw}}$. To compare the attack's effectiveness across different dimensions, we fix $L_{\text{raw}} $, and compare the percentages $ p(L_{\text{raw}})$, which we calculate directly from our simulation and prediction algorithm (see Appendix \ref{apendix:accuraciessimulation} for details).
\par
The attack was studied for $d=2$ and $d=4$ at a fixed raw key length of $32$ bits, which corresponds to the 16-qudit sequences analyzed in the preceding sections for $d=4$. The simulation results are shown in Fig.~\ref{fig:Figure5} for both detections regimes: high-extinction, where Eve can only discern type-3 back-reflections, and low-extinction, where Eve can also discern type-2 back-reflections. Across the two dimensions and the two detection regimes, half-integer $\nu$ values corresponded to a higher percentage of correctly predicted bits than integer ones. This trend is specially pronounced for $d=4$ for high-extinction values, i.e. in the case where Eve can only detect back-reflections corresponding to probe light that was never actively attenuated at the IM (type 3 back-reflections). As expected, the low-extinction values resulted in a more effective prediction for Eve across dimensions, but the contrast between low and high-extinction was more pronounced for $d=4$. For all considered $\nu$ values in the high-extinction regime, the fraction of correctly recovered bits per sifted key is lower for $d=4$ than for $d=2$: four-dimensional time-bins therefore reduce the information acquired by an eavesdropper within the studied conditions.
\par
This behaviour can be explained by how state combinations and qudit sequence length impact the CA's predictions. For a qudit sequence of length $N$, the number of possible back-reflection patterns scales as the number of qudit state combinations $d^N$. Additionally, the duty cycle of the pulses is lower in higher dimensions, decreasing the probability that the probe light passes through the IM during its transmission window on both passes. This results in a higher percentage of back-reflection patterns that are undetectable by Eve, making guessing individual qudit values more difficult at higher dimensions. Conversely, for a fixed raw key length $L_{\text{raw}}$, the required qudit sequence length decreases with higher dimensions. Although a shorter qudit sequence might seem advantageous for Eve, Appendix~\ref{apendix:accuraciessimulation} shows that the CA's prediction ratio actually increases with sequence length, as longer sequences provide more internal correlations for the algorithm to exploit. Combining all these factors, $d=4$ demonstrates greater resilience against the proposed attack than $d=2$.
\par
We note that our analysis concerns a conservative strategy, where Eve maximizes the prediction accuracy and refrains from predicting a qudit when the CA does not achieve full certainty. Applying uninformed random guessing over a $32$-bit raw key yields identical success probabilities for both dimensionalities ($0.25^{16} = 0.5^{32}$). However, applying random guessing after the attack, to qudits whose value Eve is not $100$\% certain of, leads to asymmetrical results across different $d$. This is due to two reasons: first, the number of unsure qudits can depend on the dimensionality $d$; second, for $d=4$, the CA may narrow down the possible values of an unpredicted qudit to a subset of candidates, rather than leaving all four states equiprobable. While a comprehensive analysis of hybrid guessing strategies lies outside the scope of this work, under the conservative zero-error strategy , $d=4$ consistently demonstrates greater resilience against the proposed attack.
\par
\section{Discussion}\label{secIV}
While this study focuses on specific values of the normalized round-trip time $\nu$, the methodology provides a practical toolbox for assessing Trojan-horse vulnerabilities in prepare-and-measure time-bin QKD. Eve's ability to reliably distinguish the quantum states emitted by the transmitter is a non-linear function of $\nu$, the transmitted qudit sequence, the total system attenuation and the state dimensionality. In a practical deployment, for example, using the bin width of $\tau = 840$~ps from \cite{Vagniluca2020}, the range of $\nu$ analyzed here corresponds to reflection points located approximately $9$~cm to $73$~cm from the IM. These distances are representative of internal components such as fiber pigtails or connector interfaces. To allow for system-specific security analyses \cite{BondarKlim_etall} against this type of attack, we have provided an open-access simulator \cite{LopesDaCosta2026_simulator} that accounts the hardware-specific parameters that influence Eve's ability to guess the qudit sequence.
\par
To protect against this attack, Alice can, of course, employ the typical countermeasures for Trojan-horse attacks, which aim at increasing the total attenuation that Eve's probe light will experience \cite{NGisinCountermeasures, Dixon2017}. Considering that Eve's ability to guess the qudit sequence increases with increasing sequence length $l$ when using our correlation-assisted prediction algorithm (Appendix \ref{apendix:accuraciessimulation}), countermeasures should be implemented to ensure that she can't predict any qudit in the limit $l\rightarrow\infty$. Devices such as isolators or spectral filters \cite{NGisinCountermeasures}, together with watchdog detectors, can neutralize the attack if Eve is no longer able to discern any back-reflections. Therefore, in a real attack scenario, the total attenuation of the setup will be higher than the one of our simplified experimental setup, mainly due to higher losses at the coupling of the probe light, the low reflectivity of the actual reflection point and the possible countermeasures Alice can implement. However, Eve can also respond to the countermeasures by increasing the power of her probe light, as long as she doesn't surpass the damage threshold of any of Alice's components, or triggers any watchdog detectors. Alternatively, she can deploy a detection system with higher sensitivity, such as single-photon detectors, or use a different wavelength than Alice’s operational one \cite{NJainRiskAnalysis,Borisova2020,PhysRevApplied.20.014038,Nasedkin2022}. Here, we have considered that the eavesdropper employs a classical photo-detector. A natural next step would be to analyze the attack using single-photon detectors, where researchers strive for increasing vertical resolution through photon-number-resolving capabilities \cite{Divochiy2008,sauer2023resolvingphotonnumbersusing}
\par
Importantly, the results found here add another countermeasure that can be deployed by Alice for time-bin QKD: the choice of the normalized round-trip time and the dimensionality of the time-bins. In fact, when reflection points are not avoidable, for a fixed time-bin width $\tau$, our results show that Alice can lower the viability of this type of attack by placing them either close to the intensity modulator, or such that the time that light takes to reach them after exiting the modulator is an integer multiple of the bin width. Conversely, if the positions of the reflection points are fixed, the same results can be achieved by accordingly changing the bin-width $\tau$. If the time that the probe light takes to reach the reflection point is an integer multiple of the bin width, the average attenuation the it suffers decreases. Meanwhile, minimizing the normalized round-trip time by placing the reflection points closer to the IM, or increasing the bin-width, reduces the amount of different qudit states that the probe light spans and therefore decreases qudit correlations available to Eve.
\par
This attack targets the Z-basis states since they are sent with much higher probability and use a simpler analysis setup. Nonetheless, since X-basis states are also modulated at the IM, their presence will affect the amount of Z-basis states that can be guessed by Eve. In fact, the IM modulates X-basis states by shaping a pulse of bin width $\tau$ in every temporal mode $\ket{t_n}$, such that the probe light experiences less attenuation during the encoding of an X-basis state compared to the one of a Z-basis state. Therefore, X-basis states create extra distinct optical patterns of back-reflections returned to Eve. Moreover, their position in the key is known by Eve from Alice and Bob's classical communication when exchanging the basis choice. Since Eve does not guess the values of the phase states, she knows where they lie in the key and they generally imply more diverse back-reflections with higher detectability, their presence generally increases the number of correctly predicted Z-basis states. A more detailed analysis on this can be consulted in Appendix~\ref{appendix:phasestates}.
\section{Conclusion}
In this work, we have experimentally demonstrated a Trojan-horse attack against high-dimensional time-bin states. To do so, we developed a simulation of the attack and a prediction algorithm that exploits correlations in the probe signal to optimize the number of qudits Eve is able to guess correctly. We performed the attack against different values of the normalized round-trip delay, $\nu$, which can be mapped to points of reflection between the intensity modulator and the laser in QKD systems. The attack's performance has shown to depend on several parameters, including the dimensionality of the time-bin states $d$, the length and value of the transmitted qudit sequence, the total attenuation of Alice's system, and the relation between the time-bin width $\tau$ and the position of the reflection point. We have also used our simulation to compare the performance of the attack in a two-dimensional and a four-dimensional time-bin system. Overall, we found that four-dimensional time-bins offer higher safety, within the range of considered $\nu$ values. 
\par
Since the attack's effectiveness is highly dependent on the position of reflection points, we conclude that every setup employing time-bins should perform a specific safety analysis against the proposed type of Trojan-horse attack. In practice, an optical time-domain reflectometer can be used to find the position of reflection points between the intensity modulator and the laser. A system-specific analysis then allows to quantify the amount of qudits in a sequence that an eavesdropper is able to predict for the specific set of reflection points. 
\par
Beyond quantifying the vulnerability presented here, we note that the methodology here presented is directly relevant to security evaluation and certification. Theoretical security proofs establish an upper bound on the information available to an eavesdropper, valid under a defined set of assumptions about the device. In contrast, a demonstrated attack such as this provides a concrete and reproducible lower bound. If it approaches or exceeds a system's certified security margin, then the proof's assumptions do not hold for the physical implementation. Our simulation and prediction framework can therefore serve as a practical tool for probing whether the side-channel leakage of a time-bin QKD implementation remains within its claimed theoretical bounds, complementing formal security proofs.


\section*{DATA AVAILABILITY STATEMENT}
The data that supports the findings in this study is available from the corresponding author upon reasonable request. The simulator tool to calculate the amount of qudits in a sequence that Eve is able to correctly predict is available on https://doi.org/10.5281/zenodo.24781512 \cite{LopesDaCosta2026_simulator}.

\section*{FUNDING}
This research was funded by the BMFTR-project O-PEN (FKZ: 16KIS2015). The author B.C. gratefully acknowledges the financial support from Fundação para a Ciência e Tecnologia (FCT, Portugal), through doctoral grant 2024.06303.BDANA and project UIDB/04540/2020 contract LA/P/0095/2020.

\section*{AUTHOR CONTRIBUTIONS}
C.S. and F.S. proposed and directed the research. B.L.D.C. carried out the experiment, postprocessing and simulations. C.S. supervised results and methodology. B.L.D.C. wrote the manuscript, with contributions from C.S. and F.S. All authors discussed the results and reviewed the manuscript.

\appendix

\section{Impact of \texorpdfstring{$\nu$}{nu} on Detection Regimes}
\label{appendix:attenuation_backreflections}
The detectability of back-reflections is governed by the time of arrival of the probe light to Alice's IM. The different optical power of back-reflections can be defined via the systematization of the cumulative modulations the probe light experiences during its two passes through the IM. To do so, we model the continuous-wave probe light as divided into segments of bin-width $\tau$, with each segment undergoing two passes through the IM before returning to Eve as a back-reflection. 
\begin{figure}
    \centering
    \includegraphics[width=\linewidth]{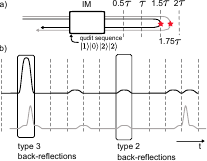}
    \caption{Schematics of different types of back-reflection during the encoding of $3$ time-bin qudits at the IM. An example is shown for integer $\nu = 3$ (black) and half-integer $\nu = 3.5$ (gray) round-trip times. Probe-light being reflected at the points schematized in sub-figure (a) leads to the optical waveforms represented in sub-figure (b) arriving to Eve.}
    \label{fig:appendixA_schematic}
\end{figure}
\par
We first consider integer values of the normalized round-trip time ($\nu \in \mathbb{Z}$). In this case, each bin-width segment of the probe light always experiences the complete intensity modulation applied to a full time-bin at the IM; therefore each back-reflection type corresponds to a single, unique power level. For type 3 back-reflections, after passing through the IM transmission window a first time, the probe light segment returns exactly at the begging of another transmission window. The peak power of type 3 back-reflections is, therefore, 
\begin{equation}
    P_{\text{type 3}} = P_0 10^{-\text{IL}/10},
\end{equation}
where $P_0$ is the injected power and $\text{IL}$ the total insertion loss. Conversely, type 2 back-reflections correspond to probe-light segments that are attenuated by the ER during only one pass, resulting in a peak pulse power of
\begin{equation}
    P_{\text{type 2}} = P_0 10^{-(\text{IL} + \text{ER})/10}.
\end{equation}
Finally, the average pulse power of type 1 back-reflections is
\[
P_{\text{type 1}} = P_0 10^{-(\text{IL} + 2\text{ER})/10},
\]
\par
Now, for non-integer $\nu$, the temporal misalignment of the probe-light segments and the IM transmission windows results in more than one pulse shape for each back-reflection class. Let $S = \nu - \lfloor \nu \rfloor$ be the fractional component of the round-trip time. For type 3 back-reflections, when the probe light segment returns to the IM for its second pass during the transmission window, there are now two possibilities:
\begin{itemize}
    \item The IM shapes the probe light segment's intensity during a $S\tau$ window and applies its extinction ratio during $(1-S)\tau$;
    \item The IM shapes the probe light segment's intensity during a $(1-S)\tau$ window and applies its extinction ratio during $S\tau$.
\end{itemize}
Assuming Eve employs a high-bandwidth detector, such that $\text{min}(S\tau, (1-S)\tau)$ exceeds the response time of her equipment, her detection capabilities are limited by the peak-power of the back-reflections. In this case, each class of back-reflection discussed in Sec.~\ref{sec:Implementation} will result in two types of detection regimes. 
\par
Notably, when $\nu$ is a half-integer ($S = 0.5$), the two pulse types in each back-reflection class converge ($S = 1-S = 0.5$). In this specific scenario, the two pulses possess identical temporal widths and effective peak powers. Consequently, the system reverts to a one-to-one relationship between back-reflection classes and detection regimes, similar to the integer case, albeit with reduced pulse widths. This explains why the binary division into two regimes holds for both integer and half-integer values of $\nu$, as observed in our experimental results.


\section{Prediction algorithm}\label{apendix:prediction_algorithm} 
In the single-cycle algorithm (SA), for a given optical signal with the time span of a qudit, Eve will find which of her simulated signals most resembles it. To do so, we have used normalized zero-lag correlations, but other approaches can be implemented. In such an algorithm, Eve uses the matching result to predict the value of a single qudit. If there is more than one valid qudit value, the algorithm refrains from guessing. Applying this strategy results in information loss, since Eve is not taking full advantage of the correlations between qudits that are created by Eve's light passing the modulator twice. Additionally, there is no way for Eve to know whether the algorithm made a mistake when finding the best signal match - if the optical signals are noisy and correlations between optical and simulated signals are not perfect, there will be unidentifiable errors in her predicted key. 

In the correlation-assisted algorithm (CA), Eve will use the optical signal to make a prediction over all qudit values which influence the probe light pattern. For a given protocol dimensionality $d$, the normalized round-trip time $\nu$ determines the number of qudits whose modulation will be fully or partially experienced by the probe light,
\begin{equation}
\label{eq:Nmod}
    N_{\text{mod}} = \begin{cases}
        2, & \text{if } \nu \leq d \text{ or } d \mid \nu \\
        3, & \text{otherwise},
    \end{cases}
\end{equation}
and the number of qudits whose modulation is skipped by the probe light,
\begin{equation}
    \label{eq:NSkip}
    N_{\text{skip}}  = \begin{cases}
        0, & \text{if } \nu \leq d \\
        \left\lfloor \frac{\nu-d}{d} \right\rfloor, & \text{otherwise}.
    \end{cases}
\end{equation}
These two parameters are crucial for mapping optical signals received by Eve to sequences of qudits in Alice's transmitted qudit sequence. For example, consider the case $d=4$ and $\nu=8.5$, which is one of the experimentally analyzed configurations in Section~\ref{seq:Experimentalresults}. From Equations~\ref{eq:Nmod} and~\ref{eq:NSkip}, it follows that $N_{\text{mod}} = 3$ and $N_{\text{skip}} = 1$. This implies that for a given qudit $q_1$ modulated by Alice, Eve's probe light will suffer a modulation which depends on $N_{\text{mod}} = 3$ qudits $(q_1,q_2,q_3)$, where Alice's original string follows the order $q_1 \rightarrow q_{\text{skip}} \rightarrow q_2 \rightarrow q_3$. These correlations between qudits present in the probe light are exploited by the CA to maximize Eve's prediction ratio and accuracy when guessing the qudit sequence.
\par
When using the CA, there will be $N_{\text{mod}}$ different predictions made for each qudit in the transmitted key, except for the first $N_{\text{mod}}-1+N_{\text{skip}}$ qudits, which will have a smaller number of predictions made about them. For that reason, if the first guess does not allow to pinpoint the exact value of a certain qudit, whilst the SA would immediately refrain from guessing it, the CA will make $N_{\text{mod}}-1$ other attempts at guessing. More than increasing the probability of finding the correct qudit value, this allows to find possible mistakes in the algorithm's signal matching, since all the predictions made over the same qudit must be consistent. If they are not, the algorithm knows that it made a mistake and can either try to correct it, or output an error. If Eve chooses to correct for mistakes in the key, the algorithm will use higher-order correlations between the simulated and the optical signals to check whether they yield consistent predictions. The higher the order the algorithm searches for predictions, the more likely it is that it won't be able to converge in a final qudit value, because the amount of possible combinations which are consistent increases.


\section{Optimal Starting Point}\label{appendix:optimalstartingpoint}
To acquire the optical probe signals, an oscilloscope was connected to the photo-detector, and triggered by an electrical signal from an arbitrary waveform generator (AWG). For each random key, the AWG emitted an electric signal to the IM, forming the RF voltage pulse, and a second synced signal to trigger the oscilloscope. This trigger allowed the synchronization of the optical probe signal to the respective qudit sequence. 
\begin{figure}[ht]
\includegraphics[width=\linewidth]{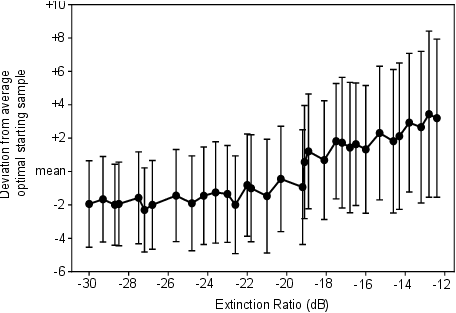}
\caption{\label{fig:optimalpointvariation} Average optimal starting sample for the experimental data of Figure~\ref{fig:Figure3}, obtained for different Extinction Ratios (ERs) of the intensity modulator, and a fixed normalized round-trip delay of $\nu = 8.5$. Error bars represent the standard deviation across trials. The vertical axis is centered around the overall average for all ERs.}
\end{figure}
\par
We define the optimal starting point as the initial sample of the oscilloscope that corresponds to the best attack results, i.e. maximizes the number of predicted qudits per key whilst maintaining a key accuracy of $100\%$. Figure~\ref{fig:optimalpointvariation} shows the average optimal starting point for the experimental data of Figure~\ref{fig:Figure3} in high-extinction, for a total of $3600$ different random keys, each corresponding to a single oscilloscope trace. The results show an increase of the optimal point with decreasing extinction ratio which may be due to clock drift or slow changes in the setup. Additionally, as discussed in Appendix~\ref{apendix:IM}, increasing the ER in our setup implied some pulse shape distortions which might influence the optimal starting point. Nonetheless, the standard deviation for each average point is still considerable, averaging around 3 samples. Given the oscilloscope's sampling frequency of $5$~GHz, this corresponds to a shifting of $0.6$~ns.
\par
\begin{figure}[ht]
\includegraphics[width=\linewidth]{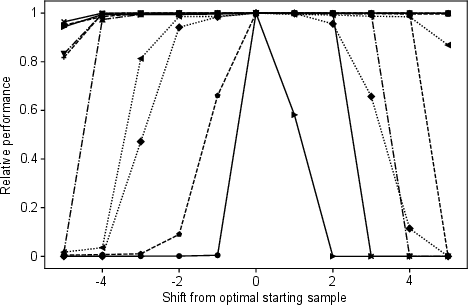}
\caption{\label{fig:performance_samplevariation} Representative normalized performance curves when the initial sample is shifted from the optimal point, clustered into ten distinct behaviors, using K-means clustering. Each curve is normalized to the number of qudits predicted by the algorithm at the optimal starting point ($0$ shift).  }
\end{figure}

Figure~\ref{fig:performance_samplevariation} shows behaviors by the algorithm when the starting point used is shifted from the optimal one, considering again the experimental data of Figure~\ref{fig:Figure3} for high-extinction. Each curve is normalized to the number of qudits predicted at the optimal starting point, i.e. a shift of zero. Ten representative behaviors across all considered keys are shown. 

Although some keys yield results which are robust against the shifting of the starting point, $67\%$ of the keys will not be predictable when the shifting is larger than $5$, equivalent to $1$~ns. Timing drifts are therefore of importance to an eavesdropper, and must be mitigated. In a practical attack, Eve can employ a combination of synchronization techniques to ensure she is at the optimal point. These can entail, for example, passively tapping a small fraction of the bright optical pulses traveling between the parties containing timing information \cite{Jain.2014} and using intermediate communications between parties where states are revealed, e.g. alignment steps. 


\section{Intensity Modulator}\label{apendix:IM}
The Intensity Modulator (IM) used to create the time-bin states was a high extinction ratio ($> 30$~dB) $\text{LiNbO}_3$ Mach-Zehnder interferometer \cite{exailMXLN2024}. For continuous wave electromagnetic radiation entering the device with input intensity $I_0$, the output intensity is given by
\begin{equation}
    I(t) = I_0\Big(\frac{T_c+T_d}{2} + \frac{T_c-T_d}{2}\cos\Big(\frac{\pi}{V_{\pi}}V(t)-\phi\Big)\Big),
\end{equation}
where $V(t)$ is the applied voltage, $T_c$ and $T_d$ are the transmissions at constructive and destructive interference, respectively, $V_\pi$ is the half-wave voltage, and $\phi$ accounts for a phase mismatch between the interferometer arms.
\par
The extinction ratio (ER) of the modulator,
\begin{equation}
    \text{ER} = 10\log_{10}\frac{I_{max}}{I_{min}},
\end{equation}
quantifies the ratio of output intensities at constructive and destructive interference. To generate time-bin states, a continuous-wave light is modulated such that the intensity is minimized during the empty time bins and maximized during the occupied time bins. This is achieved by applying a DC bias voltage $V_{\text{bias}}$ that sets the IM at destructive interference, i.e., $V(t) = V_{\text{bias}}$, in the absence of a pulse. When a photon is to be generated in a given temporal mode, an RF voltage pulse $V_p(t)$ is applied, corresponding to a total voltage $V(t) = V_{\text{bias}} + V_p(t)$ that sets the device at constructive interference. 
\par
\begin{figure}[ht]
\includegraphics[width=\linewidth]{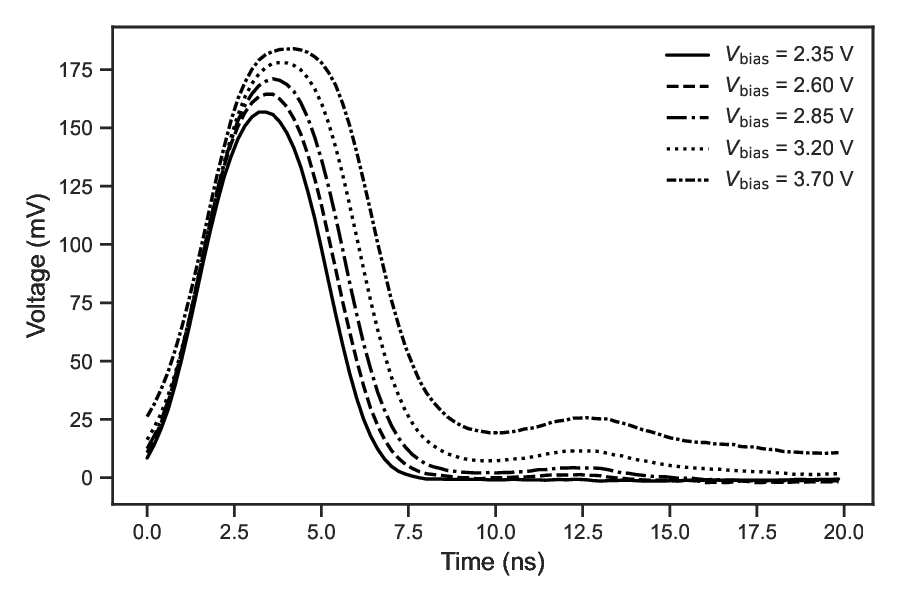}
\caption{\label{fig:pulseshape_varyingVBias} Optical pulse shapes at the output of the intensity modulator (IM) under a sine RF voltage pulse with amplitude $V_\pi$, for different values of the bias voltage $V_{\text{bias}}$.}
\end{figure}

We consider an RF voltage sine pulse with an amplitude equal to $V_\pi$. In this case, the effective extinction ratio is given by
\begin{equation}
\label{eq:appendixIM-ERmodel}
   \text{ER} = 10\log_{10} \frac{(T_c + T_d) - (T_c - T_d) \cos\left( \Delta \right)} 
    {(T_c + T_d) + (T_c - T_d) \cos\left( \Delta \right)},
\end{equation}
where $\Delta = \frac{\pi}{V_\pi} V_{\text{bias}} - \phi$ depends on the bias voltage applied to the modulator. Figure~\ref{fig:pulseshape_varyingVBias} shows optical pulses obtained experimentally at the IM output for different bias voltages, considering the aforementioned RF voltage. The pulses corresponding to lower bias voltages show a more well-defined shape and a lower noise floor, showing that these are the optimal voltages to operate the device. As the voltages increase, the noise floor of the pulses also increases, lowering the effective extinction ratio. Nevertheless, as we move away from optimal bias voltage values, shape distortions start to become apparent, such as an increase of the full width to half maxima, an increase of the maximum pulse power, and a bump in the pulse's tail. Bearing in mind the objective of quantifying Eve's ability of guessing the qudit sequence for different extinction ratios of the modulator, these distortions should not affect our overall average results. However, they can sightly worsen the behavior of the prediction algorithm, since they create systematic differences between the simulated pulses and the experimentally obtained ones. 
\par
\begin{figure}[ht]
\includegraphics[width=\linewidth]{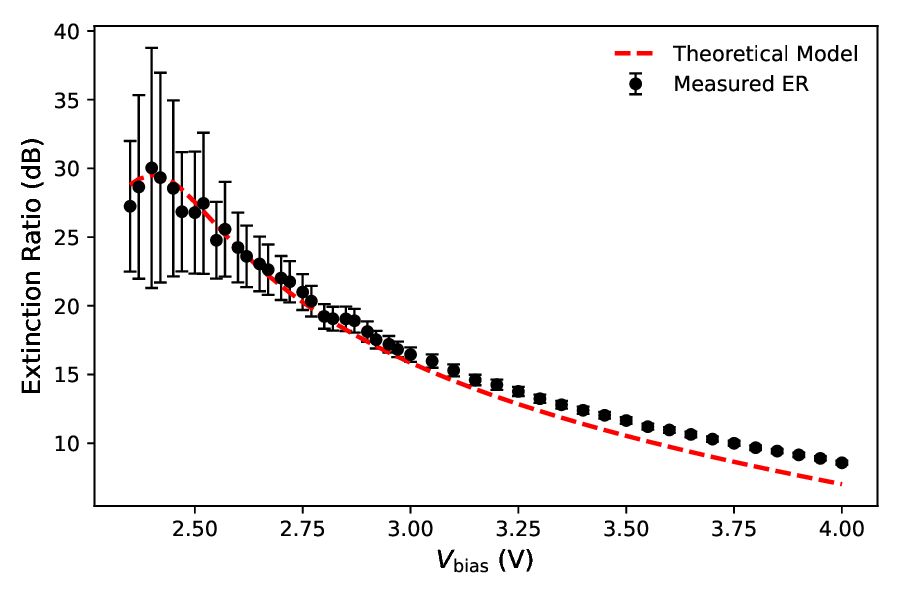}
\caption{\label{fig:er_fit} Extinction ratios of the intensity modulator obtained experimentally for different values of the bias voltage $V_{\text{bias}}$. Fit to the theoretical expectation introduced in Equation~\ref{eq:appendixIM-ERmodel}}
\end{figure}

The result of fitting the experimentally obtained extinction ratios to the expected theoretical behavior of Equation~\ref{eq:appendixIM-ERmodel}, is shown in Figure~\ref{fig:er_fit}. From this fit, the phase mismatch $\phi$ was extracted to be used by the computer simulation.
We note that the experimental errors for lower extinction ratios are considerably high. These extinction ratios are calculated by fitting the pulses coming out of the IM with a gaussian-like function, in order to extract pulse parameters, such as the peak height and the baseline. As the ER value increases, the baseline of the pulse gets increasingly undistinguishable from the noise floor of the oscilloscope, yielding higher experimental errors.


\section{Simulating the CA's Prediction Ratio}\label{apendix:accuraciessimulation}
To extend our analysis to arbitrary values of $\nu$ and $d$ without relying solely on experimental data, we developed a numerical method to simulate the CA's prediction ratio across different system configurations. In this approach, simulated back-reflected optical signals are used as direct inputs to the prediction algorithm, allowing us to map each qudit sequence to the exact number of qudits Eve can correctly predict. Notably, we assume a conservative strategy where Eve only makes a prediction when the CA achieves full certainty. These simulations were validated against our experimental findings and subsequently used to evaluate the resilience of higher-dimensional systems in Section~\ref{sec:Results}. In this appendix we describe the step-by-step methodology behind these prediction ratio simulations. 
\par
We start by assuming that, for each qudit in the sequence, Eve collects a back-reflected optical signal spanning a time duration of $d\tau$. Because the probe light propagates to a reflection point and returns, a probe segment of duration $d\tau$ undergoes modulations across different time bins during its two passes through the IM. It therefore encodes information about multiple neighboring qudits, rather than a single qudit value. Nonetheless, for simplicity, we establish a one-to-one mapping, where optical signals of time length $n\times d \tau$ are used to predict qudit strings with $n$ qudits.
\par
Given a system configuration defined by $d$ and $\nu$, a back-reflected probe signal of duration $d\tau$ interacts with the emission of $N_{\text{mod}} + N_{\text{skip}}$ qudits emitted by Alice. Here, $N_{\text{mod}}$ represents the number of qudit positions whose modulation is actually imparted onto this specific probe segment during its two passes through the IM. Conversely, $N_{\text{skip}}$ denotes the number of intermediate qudit slots that are bypassed during the probe light's round-trip delay, which impart no modulation on this specific segment. The full qudit sequence spanning the time interval from when the probe segment first enters the IM at the beginning of $q_1$'s encoding until it exits the IM after its second pass is 
\begin{equation}
    q_1,q_{\text{skip}}^1,\cdots, q_{\text{skip}}^{N_{\text{skip}}},  q_{\text{mod}}^1,\cdots, q_{\text{mod}}^{N_{\text{mod}-1}}.
\end{equation}
Therefore, when evaluating the prediction for the target qudit $q_1$, Eve must account for the $N_\text{mod}-1$ neighboring qudit positions that also modulate the probe light segment. To compute the average probability of correctly predicting $q_1$, we evaluate all possible qudit sequence configurations across these modulating positions. The intermediate $N_\text{skip}$ qudits do not affect the probe segment used to predict $q_1$, and are processed later when the prediction algorithm advances to their corresponding probe light segment.
\par
As an illustrative example, consider $d=2$ and $\nu = 2$ where $N_\text{mod} = 2$ and $ N_{\text{skip}} = 0$. In the regime where Eve is only able to distinguish type-3 back-reflections, a probe-light segment of duration $d\tau$ yields a detectable, non-zero optical signal when the IM encodes the sequences $q_1q_\text{mod}^1 = |0\rangle|0\rangle$ and $|1\rangle|1\rangle$. Importantly, these two probe-light segments are distinct from one another, allowing Eve to differentiate $|0\rangle|0\rangle$ from $|1\rangle|1\rangle$. However, if the IM encodes $|0\rangle|1\rangle$ or $|1\rangle|0\rangle$, the back-reflected signal falls below Eve's detection noise floor. Because Eve can resolve the qudit state $q_1$ in only two out of the four equiprobable sequence configurations, the average prediction probability for $q_1$ from a probe-light segment of duration $2\tau$ is $50\%$. 
\par
For a specific qudit sequence $s = q_1q_2\cdots q_l$ of length $l$, we define the average probability of Eve correctly guessing it as
\begin{equation}
\label{eq:appendixSim_expectedvalue}
\overline{P_{s}} = \sum_{q_i^1,\cdots, q_j^{n}=0}^{d-1} \frac{N_{\text{guess}}(s, q_{\text{skip}}^1,\cdots, q_{\text{skip}}^{m}, q_{i}^1,\cdots, q_{j}^{n})}{d^{n}l},
\end{equation}
where $N_{\text{guess}}(S)$ denotes the number of correctly guessed qudits within the target sequence $s$, excluding the additional context qudits. 
We have also defined 
\begin{equation}
    m = \text{max}(0, N_{\text{skip}} - l + 1),
\end{equation}
such that when $m=0$, no skipped qudits appear in Equation~\ref{eq:appendixSim_expectedvalue}. Additionally, we define 
\begin{equation}
    n = N_{\text{mod}} + N_{\text{skip}} - m  - 1.
\end{equation}
Finally, the average prediction fraction of a qudit sequence of length $l$ is given by
\begin{equation}
    \overline{P^l} = \frac{1}{d^l}\sum_{i=0}^{d^l-1} \overline{P_{s_i}},
\end{equation}
where $s_i$ runs over all possible sequences of length $l$. 
\begin{figure}[ht]
\includegraphics[width=0.9\linewidth]{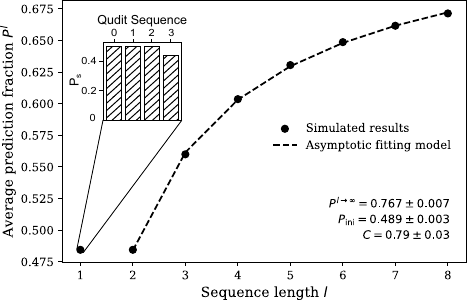}
\caption{\label{fig:appendixB_figure1} Average prediction fraction $P^l$ in a system configuration defined by $d=4$ and $\nu = 8.5$ and in the detection regime where Eve is only able to discern type-3 back-reflections. $P^l$ denotes the ensemble-averaged fraction of correctly predicted target qudits, not the probability of reconstructing the entire sequence. Each point uses a jointly processed record of multiple probe-light segments. The simulated results are fitted to the model of Eq~\ref{eq:plincreasewithl}. $P^{l\rightarrow\infty}$ decreased monotonically, with decreasing step size, as the fitting window increased from $l\leq5$ to $l\leq8$, such that the fitting results are best read as an upper estimate of the asymptotic limit. For sequences of length $l=1$, the average probability of guessing each sequence $P_s$ is also shown.}
\end{figure}
\par
The increase of the average prediction fraction $P^l$ with the sequence length $l$ arises from the joint processing of multiple probe-light segments, rather than from a change in the local measurement statistics. Although Alice prepares independent random qudits, different probe-light segments can depend on shared qudit positions. Consequently, a qudit value identified from one segment can resolve an ambiguity in another segment, allowing the CA to propagate information across the acquired record. Increasing $l$ extends the record available for this inference and can therefore increase the fraction of qudits uniquely identified. This effect concerns the length of the jointly processed measurement record, not the total key length if the processing window remains fixed.
\par
For example, for $d=2$ and $\nu = 4$, successive probe-light segments depend on $(q_1,q_3)$, $(q_2,q_4)$, and $(q_3,q_5)$. When Eve can only discern type-3 back-reflections, an undetected first segment restricts $(q_1,q_3)$ to $(1,0)$ or $(0,1)$. If the third segment identifies $q_3 = 1$, the CA can consequently infer $q_1=0$, although the first segment alone did not uniquely determine either value. The observed length dependence is parametrized by the empirical asymptotic model in Eq.~\ref{eq:plincreasewithl}.
\begin{equation}
    P^l = P^{l\rightarrow\infty} - \frac{P_\text{ini}}{l^C},
    \label{eq:plincreasewithl}
\end{equation}
Eq.~\ref{eq:plincreasewithl} is an empirical extrapolation model, where $P^{l\rightarrow\infty}$ denotes the fitted asymptotic prediction fraction, $P_\text{ini}$ the no-correlation baseline, and $C$ the convergence exponent.
\par
Figure~\ref{fig:appendixB_figure1} shows the results obtained for a system configuration defined by $d=4$ and $\nu = 8.5$, when Eve can only distinguish type-3 back-reflections. The average prediction fraction $P^l$ is shown for sequences of length $l = 1$--$8$, each data point corresponding to an average over $d^{n+l}$ predictions. Visibly, the probability increases for longer sized keys, translating the impact of the correlations between qudits in probe light. For $l=1$, Figure~\ref{fig:appendixB_figure1} also shows the values of $\overline{P_{s}}$. The behavior of $P^l$ shows that the impact of correlations between probe-light patterns starts manifesting at $l=3$.  
\par
\begin{figure}[ht]
\includegraphics[width=0.9\linewidth]{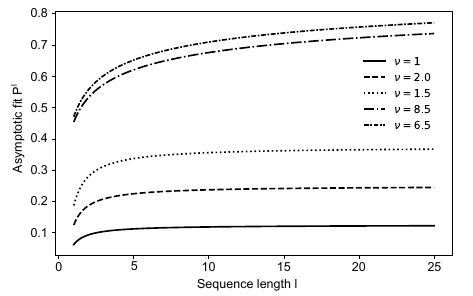}
\caption{\label{fig:appendixB_figure2} Asymptotic fits of the average probability $P^l$ for qudit sequences of length $l$, with $d=4$, in the detection regime where Eve is only able to discern type-3 back-reflections.}
\end{figure}

Figure~\ref{fig:appendixB_figure2} shows the results of the asymptotical fit to the simulation-obtained values of $P^l$, for different values of $\nu$, $d=4$ and when Eve can only discern type-3 back-reflections.
\begin{figure*}[ht]
\includegraphics[width=\linewidth]{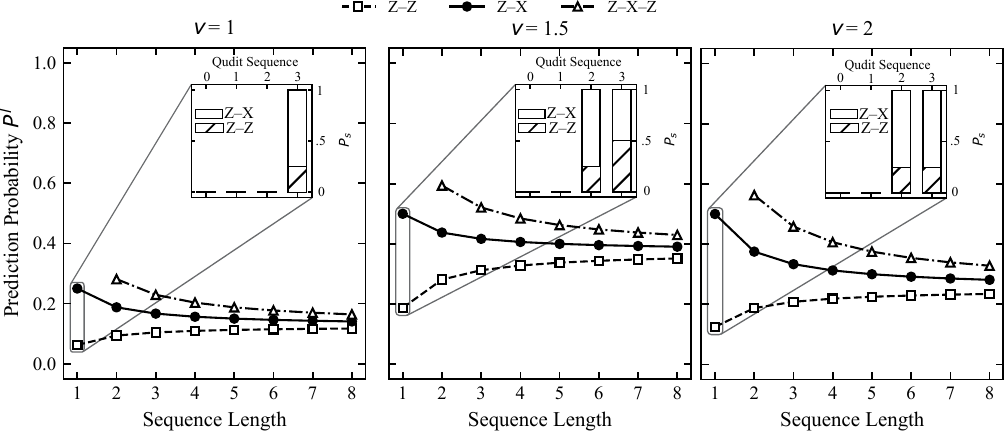}
\caption{\label{fig:phasestatesinfluence} Average probability $P^l$ of guessing a sequence of Z-basis states when there are no X-basis states (Z-Z) versus when there is an X-basis state added to the end of the sequence (Z-X) or to the middle of the sequence (Z-X-Z). Results are shown for different lengths of sequences of Z-basis states, and for different normalized round-trip values. For sequences of length $l=1$, the average probability of guessing each sequence $P_s$ is also shown for the case where no X-basis states are added (Z-Z) and for the case where the X-basis state is added after the single Z qudit (Z-X).}
\end{figure*}
\nocite{*}
\par
To highlight the importance of this model, we note that if we wanted to directly calculate $P^l$ to compare it with the experimentally obtained results for this configuration ($l=16$), displayed in Figure~\ref{fig:Figure3}, we would need to predict over $0.2$ trillion sequences. To avoid these extensive calculations, when simulating the CA's prediction ratio for different configurations, we calculated $P^l$ for some initial values and relied on the fitting results to estimate the results for larger sequences. 
\section{Impact of Phase States}\label{appendix:phasestates}
To illustrate the impact of X-basis states on the prediction accuracy of Z-basis states, we utilize our simulation to study the influence of one X-basis state on different sized sequences with $d=4$. We focus on round-trip values $\nu \leq d/2$ since they yield the simplest interference case between qudits ($N_\text{mod} = 2$, $N_\text{skip} = 0$), and therefore are the best scenario to study the influence of X-basis states. Additionally, we consider the case where only type-3 back-reflections can be discerned, since it corresponds to the detection regime where Eve correctly predicts a lower amount of qudits.
\par
Starting with the probability of guessing a single Z-basis state, we analyze two different scenarios: if it is followed by another Z-basis state or by an X-basis state. In the first scenario the average probability of guessing a Z qudit must be averaged over all possible Z qudits that can follow it, as detailed in Appendix~\ref{apendix:accuraciessimulation}. Conversely, in the second scenario, this average is not needed, since the IM modulation of the X-basis state is always the same regardless of the values of the state. The results are shown in histogram form in Figure~\ref{fig:phasestatesinfluence} for the values of $\nu=1,1.5,2$. Each histogram bin corresponds to the average probability $P_s$ of guessing a certain Z-basis state when it is followed by another Z-basis state versus by an X-basis state. For example, for $\nu = 1$, whilst the probability of guessing the Z-basis states $0$, $1$ and $2$ is $0$ regardless of the basis of the qudit that follows it, the probability of guessing a $3$ increases from $25\%$ to $100\%$ when an X-basis state follows. Similar increases can be seen for the other two values of $\nu$ considered.
\par
For longer-sized transmitted sequences the X-basis state can be placed in different positions. To illustrate the impact of its position on the prediction probability, we consider a third case where the X-basis state is placed in the middle of the sequence. The results are shown in Figure~\ref{fig:phasestatesinfluence} for increasing lengths of Z-basis state sequences. As expected, the presence of a single X-basis state increases the prediction probability of the Z-basis sequence. This increase is higher when the X-basis state is found in the middle of the sequence, since this position yields two optical patterns of higher overall intensity - the one produced by a Z-basis state followed by an X-basis state and the one produced by an X-basis state followed by a Z-basis state. When the X-basis state is found at the end of the key, only one optical pattern of increased intensity is formed, the one produced by a Z-basis state followed by an X-basis state.
\par
Generally, the impact of an X-basis state decreases for longer-sized sequences, which can be observed in Figure~\ref{fig:phasestatesinfluence}. In the case of one X-basis state for each eight Z-basis states, equivalent to an $11.1\%$ percentage of X-basis states in the overall raw transmitted key, the prediction accuracy of the Z-basis states increases on average by $3.6\%$ when the X-basis state is at the end, and by $7.3\%$ when the X-basis state is in the middle.
\par
Overall, we observe the expected increase in prediction accuracy of Z-basis states when X-basis states are included. This increase depends on the round-trip value $\nu$, the percentage of X-basis states in the transmitted qudit sequence and on their relative position in the key. Considering that X-basis states are typically sent with a much lower probability than Z-basis states, the analysis considering only Z-basis states can be interpreted as a conservative simplification that becomes increasingly accurate as the X-basis fraction decreases, since the deviation it introduces vanishes for asymptotically long keys. However, for the X-basis fractions typically used in practice (e.g. $10\%$, used in \cite{Vagniluca2020}), our results show this deviation can be non-negligible, meaning a Z-only security analysis can  underestimate Eve's ability to predict the qudit sequence.

\bibliography{apssamp}

\end{document}